%% file: Main.tex
\documentclass[conference,10pt]{IEEEtran}
\PassOptionsToPackage{table}{xcolor}

\usepackage[utf8]{inputenc}
\usepackage{textcomp}

\usepackage{amsmath,amssymb,amsfonts}
\usepackage{pifont}

\usepackage{array}
\usepackage{booktabs}
\usepackage{multirow}
\usepackage{adjustbox}
\usepackage{xcolor}
\definecolor{colorgray}{gray}{0.92}
\definecolor{darkblue}{RGB}{0,51,102}
\definecolor{midblue}{RGB}{70,130,180}
\definecolor{darkred}{RGB}{160,40,40}
\definecolor{darkgreen}{RGB}{0,100,60}
\definecolor{rowgray}{RGB}{240,240,245}

\usepackage{enumitem}

\usepackage{graphicx}
\usepackage{tikz}
\usetikzlibrary{shapes, arrows, positioning, fit, backgrounds, shadows}
\usepackage{pgfplots}
\pgfplotsset{compat=1.17}

\usepackage{algorithm}
\usepackage{algpseudocode}
\algrenewcommand\algorithmicrequire{\textbf{Input:}}
\algrenewcommand\algorithmicensure{\textbf{Output:}}

\makeatletter
\newcommand\fs@grayruled{%
  \def\@fs@cfont{\bfseries}\let\@fs@capt\floatc@grayruled
  \def\@fs@pre{\hrule height.8pt depth0pt \kern0pt}%
  \def\@fs@post{\kern2pt\hrule\relax}%
  \def\@fs@mid{\hrule\kern2pt}%
  \let\@fs@iftopcapt\iftrue}
\newcommand\floatc@grayruled[2]{%
  \setlength{\fboxsep}{2pt}%
  \colorbox{colorgray}{\parbox{\dimexpr\linewidth-2\fboxsep\relax}{{\@fs@cfont #1} #2}}}
\makeatother
\floatstyle{grayruled}
\restylefloat{algorithm}

\usepackage{balance}
\usepackage{comment}

\usepackage{cite}
\usepackage{url}
\usepackage{orcidlink}
\usepackage{hyperref}
\usepackage{cleveref}

\begin{document}

\title{
FRESCO: Evaluating Authorization Freshness Across Independently Committing Systems in Banking and Insurance
}

\newcommand{\authorbox}[5]{%
\parbox[t]{0.32\textwidth}{%
\centering
#1\\
\normalsize\textit{#2}\\
\normalsize #3\\
\normalsize #4\\
\normalsize #5%
}}

\author{%
\IEEEauthorblockN{%
\parbox{\textwidth}{%
\centering
\authorbox
{1\textsuperscript{st} Manjari Mettu~\orcidlink{0009-0009-8321-9684}}
{IEEE Member}
{Independent Researcher}
{Chandler, Arizona, USA}
{manjari2878@gmail.com}%
\hfill
\authorbox
{2\textsuperscript{nd} Sathiesh Veera~\orcidlink{0009-0000-8207-9493}}
{IEEE Senior Member}
{Independent Researcher}
{Phoenix, Arizona, USA}
{sathyvsk@gmail.com}%
\hfill
\authorbox
{3\textsuperscript{rd} Joyjit Roy~\orcidlink{0009-0000-0886-782X}}
{IEEE Senior Member}
{Independent Researcher}
{Austin, Texas, USA}
{joyjit.roy.tech@gmail.com}%
}%
}%
}

\maketitle

\input{2_Abstract}
\input{3_Introduction}
\input{4_Related_Work}

\input{5_Problem_Formulation}
\input{6_Architecture}
\input{7_Results}
\input{8_Discussion}
\input{9_Conclusion}

\balance
\bibliographystyle{IEEEtran}
\bibliography{references}

\end{document}

%% file: 2_Abstract.tex
\begin{abstract}
\looseness=-1
Banking and insurance workflows often verify authorization evidence in one system and commit business effects in another. When the two systems commit independently, evidence may change after verification, so stale decisions can still reach the ledger. Withdrawn payment consents, retroactive device-assignment corrections, and late sensor readings each impose different temporal rules. Prior authorization-consistency work does not compare enforcement strategies under these conditions. This paper introduces FRESCO (Freshness Evaluation of Strategies at Commit), which evaluates synchronous reads, pushed invalidation with a freshness limit, expiring leases, and a writer-side fence. A bitemporal reference checker scores each action against the evidence known at commit and the history known after correction. A Linux testbed ran 4{,}860 paired trials with 583{,}200 offered actions under delay, reordering, partition, and clock offset. During partition, the fence completed the most actions but recorded 1.58\% stale commits, against 0.31\% for synchronous reads. Extending the lease budget from 50 to 200~ms raised stale commits about 4.5-fold. Reconciliation applied all 4{,}387 expected adjustments without error. For payment initiation, synchronous reads and pushed invalidation reduced stale commits but did not eliminate them, while retroactive domains require reconciliation regardless of strategy. Code and data are available at \url{https://github.com/joyjitroy/FRESCO}.
\end{abstract}

\begin{IEEEkeywords}
Authorization freshness, distributed transactions, bitemporal data, open banking, insurance telematics, reconciliation.
\end{IEEEkeywords}

%% file: 3_Introduction.tex
\section{Introduction}
\label{sec:intro}

\textbf{Motivation.}
In banking and insurance, evidence is often stored in one service while business actions are committed in another. Consequently, a request may pass authorization but reach the writer after the evidence has changed. Under UK Open Banking guidance, customers can withdraw consent for variable recurring payments at any time. Subsequent payments are then unauthorized~\cite{obl2026vrpsweeping}. In insurance, a telematics provider may correct a past device assignment after pricing has used its data. A leak sensor may also report a reading~\cite{zese2021leaks} after a newer one has already informed triage. At commit, the writer must verify that the evidence still justifies the action.

\textbf{Problem.}
Checking evidence once at intake cannot detect a change made before commit. Rechecking at the writer is effective only if the writer accesses current evidence. Without a shared transaction, the writer may hold stale data, receive an update late, or lose contact with the authority. Prior work examines authorization consistency in distributed transactions~\cite{iskander2014balancing}. It does not address how prospective withdrawal, retroactive correction, and late valid evidence affect writer guarantees and subsequent corrections.

\looseness=-1
\textbf{Evaluation architecture.}
This paper introduces FRESCO (Freshness Evaluation of Strategies at Commit), which evaluates four enforcement strategies at the write boundary. The strategies are synchronous read-then-write, pushed invalidation with resynchronization and a freshness limit~\cite{openid2025caep}, expiring evidence leases~\cite{gray1989leases}, and a durable writer-side fence. The bitemporal reference checker scores each committed action at commit and after correction. A shared reconciler addresses retroactive corrections that no enforcement strategy can prevent.

\textbf{Key results.}
The evaluation addresses variable recurring payments, usage-based auto pricing, and property claims triage. During partition, the fence committed the most actions but recorded 1.58\% confirmed stale commits, against 0.31\% for synchronous reads. Increasing the lease budget from 50 to 200~ms raised confirmed stale commits from 95 to 426. Of 3{,}924 deadline overruns, 3{,}921 occurred only when the $-20$~ms offset violated the 10~ms guard. In a controlled replay, reconciliation applied all 60 expected adjustments with no missed, unnecessary, or duplicate adjustments.

\textbf{Contributions.}
\begin{itemize}[leftmargin=*, nosep]
\item B\textbf{itemporal scoring.} A reference checker separates stale commits from later corrections and bounds results where commit order is ambiguous.
\item \textbf{Strategy comparison.} A paired evaluation compares four enforcement strategies under identical fault schedules and a fixed failure-behavior specification.
\item \textbf{Temporal semantics.} An analysis shows how prospective withdrawal, retroactive correction, and late valid evidence shift work between blocking, accepting, and reconciliation.
\end{itemize}
This study does not claim to introduce commit-time authorization, leases, fences, or bitemporal storage.

%% file: 4_Related_Work.tex
\section{Background and Related Work}
\label{sec:related}

\input{Tables/T1_Related_Works}

\looseness=-1
\textbf{Authorization consistency.}
The UCON$_{ABC}$ usage control model treats authorization as continuous, allowing attributes to change during use~\cite{park2004ucon}. Zanzibar delivers externally consistent authorization decisions within one global authorization system~\cite{pang2019zanzibar}. Lee and Winslett define safety and consistency constraints for authorization decisions built from changing credentials~\cite{lee2008safety}. The Two-Phase Validation Commit (2PVC) protocol enforces policy consistency for trusted transactions across distributed cloud servers~\cite{iskander2014balancing}. In contrast, the authority and writer in FRESCO commit independently. This evaluation analyzes how each enforcement strategy responds when withdrawal, correction, and late evidence follow different temporal rules.

\textbf{Staleness control.} Leases bound how long a cached copy can be used without contacting its source~\cite{gray1989leases}. Probabilistically bounded staleness (PBS) quantifies how stale replicated reads can be~\cite{bailis2012pbs}. Fencing tokens enable a storage service to reject writes from holders whose locks have been superseded~\cite{burrows2006chubby, kleppmann2026ddia}. The OpenID Continuous Access Evaluation Profile (CAEP) pushes revocation and credential-change events to relying parties~\cite{openid2025caep}. Optimistic concurrency control validates a transaction's reads at commit, but only within a single database~\cite{kung1981optimistic}. Spanner bounds clock uncertainty and waits it out before commit~\cite{corbett2013spanner}. This research adapts leases, fencing, and pushed invalidation to evidence held by a separate authority (Table~\ref{tab:related}). It then evaluates what each approach allows to commit under delay, partition, and clock offset.

\textbf{Time and correction.}
Bitemporal data models separate the time a fact applies from when it is recorded~\cite{jensen1999temporal}. The Dataflow Model distinguishes event time from processing time, enabling late or out-of-order inputs to be assigned to the correct window~\cite{akidau2015dataflow}. Sagas use compensating actions to address the effects of committed steps~\cite{garciamolina1987sagas}. FRESCO integrates these concepts at the write boundary. 

\textbf{Domain context.}
Agentic systems increasingly act on operational evidence. AgentSOC validates the feasibility of proposed security responses before policy-compliant execution~\cite{roy2026agentsoc}. An adversarial self-critique framework for commercial underwriting keeps binding decisions with a human while automated agents prepare recommendations~\cite{roy2026underwriting}. Both approaches separate decision from action, but neither verifies whether supporting evidence remains valid when actions are committed in other systems. The workflows in this study follow the variable recurring payment consent model~\cite{obl2026vrpsweeping}.

%% file: Tables/T1_Related_Works.tex
\begin{table}[t]
\caption{Comparison with Closest Prior Work.}
\label{tab:related}
\centering
\footnotesize
\setlength{\tabcolsep}{3pt}
\renewcommand{\arraystretch}{1.12}
\resizebox{\columnwidth}{!}{%
\begin{tabular}{%
>{\raggedright\arraybackslash\columncolor{colorgray}}p{0.32\columnwidth}
w{c}{0.09\columnwidth}
>{\columncolor{colorgray}}w{c}{0.09\columnwidth}
w{c}{0.09\columnwidth}
>{\columncolor{colorgray}}w{c}{0.09\columnwidth}
w{c}{0.09\columnwidth}
>{\columncolor{colorgray}}w{c}{0.09\columnwidth}}
\hline
\textbf{Approach} & \textbf{Sep} & \textbf{Rev} & \textbf{Part} & \textbf{Retro} & \textbf{Late} & \textbf{Rec} \\
\hline
UCON$_{ABC}$~\cite{park2004ucon}              & --         & \checkmark & --         & --         & --         & -- \\
Zanzibar~\cite{pang2019zanzibar}              & $\circ$    & \checkmark & --         & --         & --         & -- \\
Lee and Winslett~\cite{lee2008safety}         & --         & \checkmark & --         & --         & --         & -- \\
2PVC~\cite{iskander2014balancing}             & \checkmark & \checkmark & $\circ$    & --         & --         & -- \\
Leases~\cite{gray1989leases}                  & \checkmark & $\circ$    & \checkmark & --         & --         & -- \\
PBS~\cite{bailis2012pbs}                      & $\circ$    & --         & --         & --         & --         & -- \\
Fencing~\cite{burrows2006chubby, kleppmann2026ddia}       & \checkmark & $\circ$    & $\circ$    & --         & --         & -- \\
Spanner~\cite{corbett2013spanner}             & --         & --         & $\circ$    & --         & --         & -- \\
CAEP~\cite{openid2025caep}                    & \checkmark & \checkmark & --         & --         & --         & -- \\
Bitemporal models~\cite{jensen1999temporal}   & --         & --         & --         & \checkmark & $\circ$    & -- \\
Dataflow Model~\cite{akidau2015dataflow}      & --         & --         & --         & --         & \checkmark & -- \\
Sagas~\cite{garciamolina1987sagas}            & \checkmark & --         & --         & --         & --         & \checkmark \\
\textbf{FRESCO (this work)}                   & \checkmark & \checkmark & \checkmark & \checkmark & \checkmark & \checkmark \\
\hline
\end{tabular}%
}
\par\vspace{2pt}
\parbox{\columnwidth}{\scriptsize \textit{Columns:} Sep, separately committing authority and writer; Rev, revocation enforcement; Part, behavior under partition; Retro, retroactive correction; Late, late event-time evidence; Rec, reconciliation of committed effects.\\
\textit{Symbols:} \checkmark, addressed; $\circ$, partially addressed; --, not addressed.}
\vspace{-8pt}
\end{table}

%% file: 5_Problem_Formulation.tex
\section{System Model and Problem Formulation}
\label{sec:problem}

\textbf{Setting.} An evidence authority $\mathcal{A}$ and a business writer $\mathcal{W}$ operate as separate processes, each with its own durable store. No transaction spans both. All communication passes through a fault-injecting proxy. The authority records evidence revisions, such as payment consent, device assignment, or sensor assignment. The writer commits business effects, such as payment initiation, pricing records, or triage updates.

\textbf{Actions.} A pending action is
\begin{equation}
q = (\mathit{id}, w, k, \theta, \tau), \qquad E(q) = \mathrm{Apply}_w(\theta).
\label{eq:action}
\end{equation}
Here, $\mathit{id}$ is the request identifier, $w$ the workflow, $k$ the evidence key, and $\theta$ the typed parameters. The relevant time $\tau$ is the commit time for payments and the capture time for telematics or sensor evidence. The effect $E(q)$ is fixed once proposed. A retry with the same $\mathit{id}$ and effect is idempotent. Reuse of $\mathit{id}$ with a different effect is rejected.

\textbf{Strategies.} The writer uses one strategy $\sigma \in \{\textsc{Sync}, \textsc{Push}, \textsc{Lease}, \textsc{Fence}\}$. Let $V_\sigma(q)$ be the evidence revision for key $k$ that the writer holds under $\sigma$ at its final check. The decision is
\begin{equation}
d_\sigma(q) =
\begin{cases}
\textsc{Commit}, & V_\sigma(q) \text{ is usable and } P_w(q, V_\sigma(q)) = 1,\\
\textsc{Hold}, & \text{otherwise},
\end{cases}
\label{eq:decision}
\end{equation}
where $P_w$ is the business predicate of workflow $w$. Usability depends on $\sigma$, for example an unexpired lease or a cache within its freshness budget. A committed effect and its audit record are written in a single writer transaction.

\textbf{Time.} Both processes sample one host monotonic reference clock. The commit of $q$ is observed as a bracket $[c^{-}(q), c^{+}(q)]$ around the database commit call. Strategy clocks may include an injected offset, but the reference clock does not.

\textbf{Faults.} The authority, writer, proxy, and instrumentation are trusted. The proxy may delay, reorder, duplicate, or drop messages and partition processes. The writer may restart. Malicious authorities, writes bypassing the enforcement point, live settlement, and multi-host clocks are outside the model.

\textbf{Evidence.} The authority stores evidence as immutable revisions. A revision of key $k$ is
\begin{equation}
r = (k, v, [s, e), \rho),
\label{eq:revision}
\end{equation}
where $v$ is the version, $[s, e)$ is the valid-time interval, and $\rho$ is the time the authority recorded it. Corrections append new revisions rather than modify existing ones. The history known at time $t$ is
\begin{equation}
H_k(t) = \{\, r \mid r.k = k,\; r.\rho \le t \,\}.
\label{eq:history}
\end{equation}
For an action with relevant time $\tau$, the applicable revision at $t$ is the revision in $H_k(t)$ with the largest $\rho$ whose interval contains $\tau$. This separates what applied at $\tau$ from what the authority knew at $t$.

\textbf{Eligibility.} Let $a_k(\tau, t)$ denote the applicable revision at $t$, with $a_k(\tau, t) = \bot$ when none exists. Eligibility at time $t$ is
\begin{equation}
G(q, t) = \mathbb{I}\big[\, a_k(\tau, t) \neq \bot \;\wedge\; P_w(q, a_k(\tau, t)) = 1 \,\big].
\label{eq:eligible}
\end{equation}
At commit, eligibility is evaluated at both ends of the bracket. For payments, $\tau$ takes the same endpoint, so $G$ is evaluated with $\tau = c^{-}$ and $\tau = c^{+}$. A committed action is stale if $G(q, c^{-}) = G(q, c^{+}) = 0$, valid if both equal one, and ambiguous otherwise. After correction, the action is evaluated against the history at the end-of-run cutoff $T$, using the $\tau$ applied at commit. A valid action with $G(q, T) = 0$ needs reconciliation. A held action is eligible but held if $G(q, h) = 1$ at its hold time $h$.

\looseness = -1
\textbf{Problem statement.} For each strategy $\sigma$, under identical action and fault schedules, the evaluation measures five sets. These are stale commits $S_\sigma$, ambiguous commits $U_\sigma$, and valid commits $V_\sigma$. The subset $R_\sigma \subseteq V_\sigma$ needs reconciliation, and $B_\sigma$ contains eligible actions held. A strategy reduces stale-write risk by shrinking $S_\sigma$ and $U_\sigma$. It pays with fewer completed commits or a larger $B_\sigma$. No strategy prevents the later corrections that produce $R_\sigma$. Algorithm~\ref{alg:checker} computes these sets from the authority's revision log, independently of the writer.

\input{Algorithm/A1_Reference_Checker}

%% file: Algorithm/A1_Reference_Checker.tex
\begin{algorithm}[t]
\caption{Bitemporal Reference Checker}
\label{alg:checker}
\small
\begin{algorithmic}[1]
\Require Committed actions $C$ with brackets $[c^{-}, c^{+}]$
\Require Held actions $D$, hold times $h$, log, cutoff $T$
\Ensure Sets $S, U, V, R, B$
\State $S, U, V, R, B \gets \emptyset$
\For{each $q \in C$}
  \State For payments, bind $\tau$ to each evaluation time
  \State $g^{-} \gets G(q, c^{-}(q))$, \quad $g^{+} \gets G(q, c^{+}(q))$
  \If{$g^{-} = g^{+} = 0$} $S \gets S \cup \{q\}$ \Comment{stale}
  \ElsIf{$g^{-} \neq g^{+}$} $U \gets U \cup \{q\}$ \Comment{ambiguous}
  \Else{} $V \gets V \cup \{q\}$ \Comment{valid}
    \If{$G(q, T) = 0$} $R \gets R \cup \{q\}$ \Comment{reconcile}
    \EndIf
  \EndIf
\EndFor
\For{each $q \in D$ with $G(q, h(q)) = 1$}
  \State $B \gets B \cup \{q\}$ \Comment{eligible but held}
\EndFor
\State \Return $S, U, V, R, B$
\end{algorithmic}
\end{algorithm}

%% file: 6_Architecture.tex
\section{Architecture and Setup}
\label{sec:architecture}

\textbf{Architecture.}
Fig.~\ref{fig:architecture} presents the FRESCO testbed.
\input{Figures/F1_Architecture}

The authority and writer run as separate Linux processes, each with its own SQLite store in write-ahead logging mode. The authority persists each revision and its outbound change event in one transaction. A fault proxy transmits all messages between the processes. The writer enforces a single strategy at its final check and commits the effect with an audit record. A shared reconciler reads the authority's correction feed and records adjustments at the writer. The reference clock and checker observe all events but do not participate in decisions. The timed evaluation ran on one x86-64 host under WSL2, with Linux kernel 6.18.58.1, Python 3.14.4, and SQLite 3.46.1.

\looseness = -1
\textbf{Strategies.}
\textsc{Sync} reads the authority before each write and holds if the read fails. Its exposure is the read-to-commit interval. \textsc{Push} maintains a local copy updated by pushed revisions. It resynchronizes at half its freshness budget and holds once the copy exceeds it. \textsc{Lease} requires an unexpired lease bound to the evidence version. The lease is checked immediately before commit, and withdrawn versions are not renewed. \textsc{Fence} installs each new revision with a local version fence and acknowledges only once durable. Without expiry, it continues on the last installed fence during a partition. Table~\ref{tab:failure} summarizes each strategy's failure behavior, fixed before any run.

\input{Tables/T2_Failure_Behavior}

\textbf{Workflows.}
Three workflows exercise different temporal rules. In banking, the writer commits a variable recurring payment initiation under standing consent. A withdrawal blocks only subsequent initiations, following the VRP consent guidance~\cite{obl2026vrpsweeping}. Each workflow rule is also checked against 36 predefined expected outcomes in the functional tests. In auto insurance, a telematics summary updates a pricing record. A later correction can change the device assignment at capture time. In property insurance, a leak reading updates claim triage. A late reading is valid if the sensor was assigned to the insured premises at capture time. Payloads are drawn from 12 policy records in the fretelematic data~\cite{dutang2024casdatasets} and 12 positive leak traces~\cite{zese2021leaks}. Consents, assignments, timings, and corrections are synthetic.

\textbf{Fault schedules.}
Each trial comprises 120 actions over 1{,}200~ms and includes eight authority revisions scheduled between 100 and 750~ms. Four invalidate evidence by withdrawing consent or reassigning a device or sensor. The other four modify evidence without affecting eligibility. In every trial, two or three revisions fall within the partition window. Schedules are fixed for each seed. Three network profiles are evaluated. The normal profile adds a 1~ms delay. The delayed profile introduces 1 to 20~ms delays with reordering, drops 1\% of initial attempts, and duplicates 5\% of updates. The partition profile additionally disconnects the link for 300 to 550~ms.

\textsc{Push} and \textsc{Lease} each use freshness budgets of 50 and 200~ms. Writer clock offsets of 0, $+10$, $-10$, and $-20$~ms are evaluated against a 10~ms guard. The guard is the margin subtracted from each evidence deadline, defined as the validation time plus the budget. A deadline overrun is a commit whose reference-clock bracket reaches its deadline. The $-20$~ms offset exceeds the guard. This yields 18 configurations per workflow and profile. With 30 paired seeds, the sweep includes 4{,}860 trials and 583{,}200 actions. All strategies replay identical schedules, and pilot seeds are excluded.

\textbf{Metrics.}
For each configuration, the stale-write rate is bounded by
\begin{equation}
\frac{|S_\sigma|}{|C_\sigma|} \;\le\; \text{stale rate} \;\le\; \frac{|S_\sigma| + |U_\sigma|}{|C_\sigma|},
\label{eq:stalerate}
\end{equation}
where $C_\sigma$ is the set of committed actions. Availability is measured by commit counts, $|B_\sigma|$, and eligible actions still pending at the horizon. Enforcement delay runs from the authority's change to the writer's enforcement event, such as fence installation or lease expiry. Latency is reported at p95, measured from worker start to durable commit. For reconciliation, correct, missed, unnecessary, and duplicate adjustments are counted, along with detection and correction delays. Strategies are compared using paired per-seed differences against \textsc{Sync}, with 95\% bootstrap intervals over 10{,}000 resamples.

\textbf{Research questions.} The evaluation addresses three research questions (RQs).
\begin{itemize}[leftmargin=*, nosep]
\item \textit{RQ1} examines how often each strategy commits a stale action and the resulting enforcement delay.
\item \textit{RQ2} considers the latency and availability costs of each strategy, including when evidence changes but the action remains eligible.
\item \textit{RQ3} examines whether valid late events are admitted, which earlier writes require reconciliation, and how quickly corrections occur.
\end{itemize}

%% file: Figures/F1_Architecture.tex
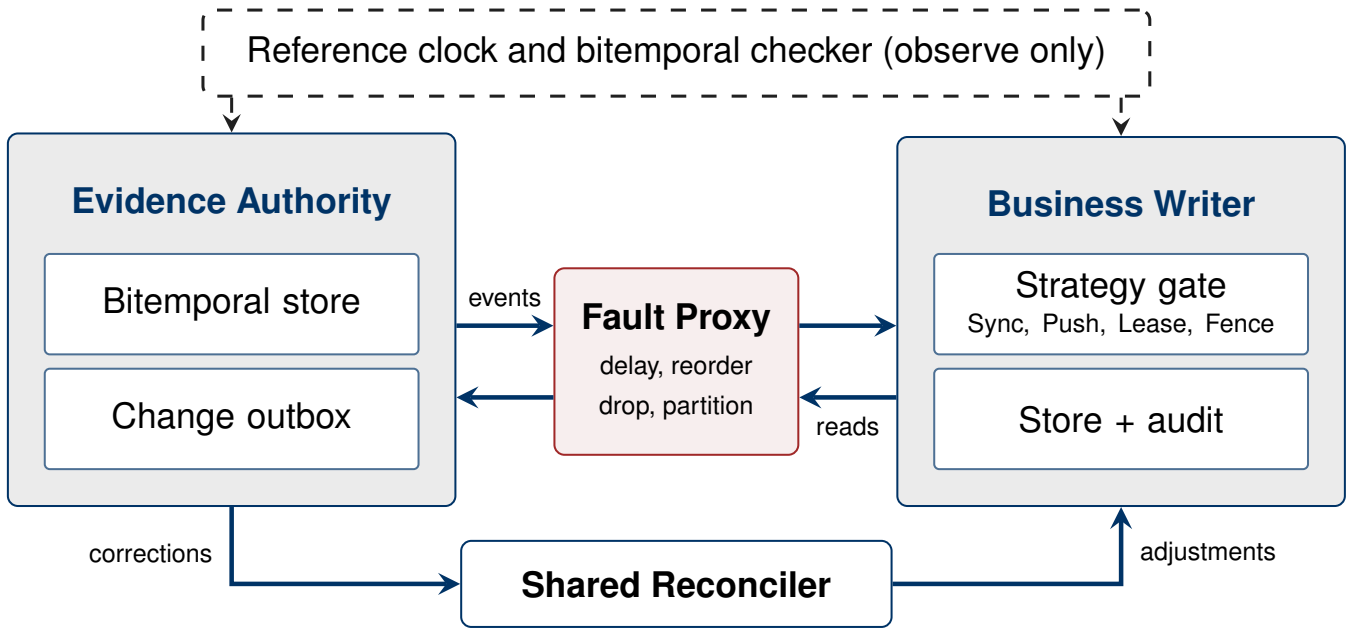
\begin{figure}[t]
\centering
\resizebox{\columnwidth}{!}{%
\begin{tikzpicture}[
  font=\sffamily\scriptsize,
  >=stealth,
  sub/.style={draw=darkblue!70, fill=white, rounded corners=1pt, align=center,
              text width=25mm, minimum height=7mm, inner sep=1.5pt},
  grp/.style={draw=darkblue, fill=colorgray, rounded corners=2pt, inner sep=2.5mm},
  proxy/.style={draw=darkred, fill=darkred!8, rounded corners=2pt, align=center,
                minimum width=17mm, minimum height=13mm, inner sep=2pt},
  rec/.style={draw=darkblue, fill=white, rounded corners=2pt, align=center,
              minimum width=30mm, minimum height=6mm},
  obs/.style={draw=gray!25!black, dashed, line width=0.6pt, rounded corners=2pt,
              align=center, minimum height=6mm, text=black},
  lab/.style={font=\sffamily\tiny, text=black},
  arr/.style={->, line width=0.9pt, darkblue},
  obsarr/.style={->, gray!25!black, dashed, line width=0.6pt}
]
\node[sub] (a1) at (0,0.4) {Bitemporal store};
\node[sub] (a2) at (0,-0.4) {Change outbox};
\node[font=\sffamily\scriptsize\bfseries, text=darkblue] (at) at (0,1.1) {Evidence Authority};
\begin{scope}[on background layer]
\node[grp, fit=(a1)(a2)(at)] (auth) {};
\end{scope}
\node[sub] (w1) at (6.2,0.4) {Strategy gate\\[-1pt]{\tiny Sync, Push, Lease, Fence}};
\node[sub] (w2) at (6.2,-0.4) {Store + audit};
\node[font=\sffamily\scriptsize\bfseries, text=darkblue] (wt) at (6.2,1.1) {Business Writer};
\begin{scope}[on background layer]
\node[grp, fit=(w1)(w2)(wt)] (writer) {};
\end{scope}
\node[proxy] (proxy) at (3.1,0) {\textbf{Fault Proxy}\\[1pt]{\tiny delay, reorder}\\{\tiny drop, partition}};
\draw[arr] (auth.east |- 0,0.25) -- (proxy.west |- 0,0.25) node[midway, above, lab] {events};
\draw[arr] (proxy.east |- 0,0.25) -- (writer.west |- 0,0.25);
\draw[arr] (writer.west |- 0,-0.25) -- (proxy.east |- 0,-0.25) node[midway, below, lab] {reads};
\draw[arr] (proxy.west |- 0,-0.25) -- (auth.east |- 0,-0.25);
\node[rec] (rec) at (3.1,-1.55) {\textbf{Shared Reconciler}};
\draw[arr] (auth.south) |- node[pos=0.3, left, lab] {corrections} (rec.west);
\draw[arr] (rec.east) -| node[pos=0.7, right, lab] {adjustments} (writer.south);
\node[obs, minimum width=66mm] (chk) at (3.1,2.15) {Reference clock and bitemporal checker (observe only)};
\draw[obsarr] (chk.south -| auth.north) -- (auth.north);
\draw[obsarr] (chk.south -| writer.north) -- (writer.north);
\end{tikzpicture}%
}
\caption{FRESCO testbed. The authority and writer commit independently, and all messages pass through the fault proxy. The checker observes but does not decide.}
\label{fig:architecture}
\vspace{-8pt}
\end{figure}

%% file: Tables/T2_Failure_Behavior.tex
\begin{table}[t]
\caption{Frozen Failure Behavior per Strategy.}
\label{tab:failure}
\centering
\footnotesize
\setlength{\tabcolsep}{3pt}
\renewcommand{\arraystretch}{1.12}
\resizebox{\columnwidth}{!}{%
\begin{tabular}{%
>{\raggedright\arraybackslash\columncolor{colorgray}}p{0.11\columnwidth}
>{\raggedright\arraybackslash}p{0.30\columnwidth}
>{\raggedright\arraybackslash\columncolor{colorgray}}p{0.32\columnwidth}
>{\raggedright\arraybackslash}p{0.28\columnwidth}}
\hline
\textbf{Strategy} & \textbf{Unreach.} & \textbf{Update} & \textbf{Restart} \\
\hline
\textsc{Sync}  & Hold & Re-read on each attempt & Re-read before retry \\
\textsc{Push}  & Use cache to max-age, then hold & Apply in version order, never extend age & Restore only if deadline verifiable \\
\textsc{Lease} & Use lease to expiry, then hold & Ignore expired or replayed grants & Restore lease, never renew \\
\textsc{Fence} & Continue on last fence & Install in version order & Restore last fence \\
\hline
\end{tabular}%
}
\par\vspace{2pt}
\parbox{\columnwidth}{\scriptsize \textit{Columns:} Unreach., authority unreachable; Update, delayed, dropped, duplicated, or reordered update; Restart, writer restart.}
\vspace{-8pt}
\end{table}

%% file: 7_Results.tex
\section{Results}
\label{sec:results}

\textbf{Local regression baseline.}
A single-store SQLite suite of 36 cases, with 12 per workflow, evaluated the need for execution-time rechecking. The test compared intake-only checking to workflow-specific and shared execution-time rechecks. Intake-only checking matched 27 expected outcomes, while both workflow-specific and shared rechecks matched all 36. In every workflow, intake-only checking failed the same three cases: evidence changed after queueing, verifier unavailable, and execution at expiry. In a mixed workload of 6,480 operations, 432 requests reached their evidence cutoff. Both rechecks correctly held these, while intake-only checking committed them. Median trial p95 latency differed from intake-only checking by $-0.41$ to $+0.64$~ms, with overlapping ranges, indicating no clear latency penalty. Archived decision replay, forced-stop recovery, and commit-order checks passed 6/6, 3/3, and 6/6, respectively.

\textbf{Distributed functional checks.}
All 44 functional scenarios passed across the four strategies. \textsc{Sync} held writes when its authority read failed. \textsc{Push} and \textsc{Lease} held writes after evidence expired, and restarts preserved the original deadline. \textsc{Fence} continued committing during partition, as specified. These checks used fixture ticks and established behavior only, not rates. Eight timed boundary checks also passed. All checks also passed on the Linux testbed.

\textbf{Stale commits (RQ1).}
Table~\ref{tab:results} reports the zero-offset reference configurations. Under normal delivery, all four strategies maintained stale commits at or below 0.16\%. Approximately 1 {,}100 of 10{,}800 actions were held in each row of the normal profile because the scheduled evidence changes made them ineligible by design. During partition, the fence recorded 156 confirmed stale commits among 9{,}861 commits, against 29 among 9{,}323 for synchronous reads. Table~\ref{tab:workflow} shows the same pattern across workflows, with \textsc{Sync} lowest and the fence highest. For VRP under partition, paired over 30 seeds, the fence added a median of 1.67 more stale commits per 100 offered actions than synchronous reads (95\% interval 0.83 to 2.08). The medians for auto and P\&C were both 0.83, with intervals of 0 to 0.83 and 0.83 to 1.67. Synchronous reads were not stale-free, since a separate authority read is not serialized with the subsequent write. Fence installation p95 increased from 2.6~ms under normal delivery to 21.4~ms when delayed and 230.5~ms during partition. This growth explains the fence's higher exposure. For the other strategies, enforcement depends on request arrival and is therefore not reported as a separate delay.

\input{Tables/T3_Result}

\input{Tables/T6_Workflow_Partition}

\begin{figure*}[t]
\centering
\includegraphics[width=\textwidth]{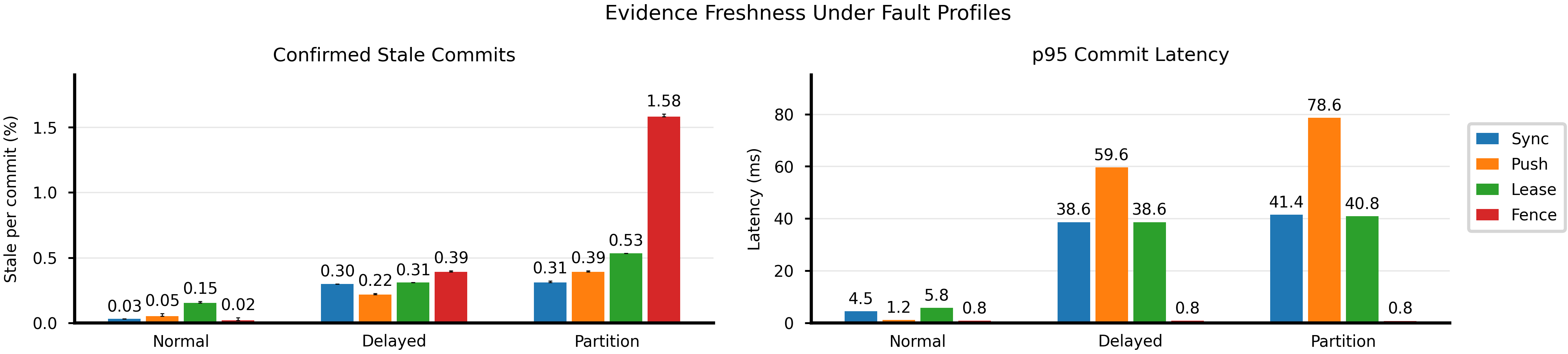}
\caption{Stale commits per commit and p95 worker-to-commit latency by fault profile at zero clock offset. \textsc{Push} and \textsc{Lease} use 50~ms. Bars show confirmed stale commits. Whiskers add ambiguous commits and reflect commit-order uncertainty, not variation across trials.}
\label{fig:tradeoff}
\vspace{-8pt}
\end{figure*}

\textbf{Availability and latency (RQ2).}
Fig.~\ref{fig:tradeoff} presents the cost analysis. No reference configuration retained an action deemed eligible by the checker at disposition. All 32 eligible holds occurred outside the reference configurations, with \textsc{Push} at 50~ms and a $+10$~ms offset. The cost appeared instead as fewer commits, with synchronous reads committing the fewest during partition (Table~\ref{tab:results}). The fence maintained p95 commit latency below 1~ms, whereas synchronous reads reached 41.4~ms and \textsc{Push} reached 78.6~ms. These latency differences reflect different committed populations. Lengthening the lease from 50 to 200~ms increased confirmed stale commits from 95 of 28{,}777 commits (0.33\%) to 426 of 29{,}264 commits (1.46\%). \textsc{Push} remained at 0.22\% under both budgets, with 63 of 28{,}881 and 65 of 29{,}118. An outstanding lease remains usable until expiration, whereas \textsc{Push} drops its copy upon receiving an invalidation. Nearly all deadline overruns, 3{,}921 of 3{,}924, occurred when the $-20$~ms offset violated the 10~ms guard. The remaining three occurred at the $-10$~ms offset, which sits exactly at the guard boundary.

\textbf{Late evidence and reconciliation (RQ3).}
In the controlled replay, the reconciler applied all 60 expected adjustments to 120 historical auto pricing records, with no missed, unnecessary, or duplicate adjustments. Detection p95 occurred 7.8~ms after the authority recorded the correction, and the durable adjustment followed within 0.1~ms. Table~\ref{tab:reconciliation} summarizes the end-to-end results. Across the four strategies, all 4{,}387 unambiguously expected adjustments were applied. The fence produced the most adjustments (1{,}184) because it committed the most auto actions. Detection p95 was approximately 220~ms for each strategy. Unlike the controlled replay, end-to-end detection includes event delivery, which explains the longer time. Functional checks confirmed that valid late property readings are admitted, and the newer triage timestamp is preserved. Withdrawal in VRP applies only forward, so no banking reconciliation was required.

\input{Tables/T4_Reconciliation}

%% file: Tables/T3_Result.tex
\begin{table}[t]
\caption{Timed Results at Zero Clock Offset.}
\label{tab:results}
\centering
\footnotesize
\setlength{\tabcolsep}{3pt}
\renewcommand{\arraystretch}{1.12}
\resizebox{\columnwidth}{!}{%
\begin{tabular}{%
>{\raggedright\arraybackslash\columncolor{colorgray}}p{0.12\columnwidth}
w{l}{0.12\columnwidth}
>{\columncolor{colorgray}}w{r}{0.12\columnwidth}
w{r}{0.09\columnwidth}
>{\columncolor{colorgray}}w{r}{0.09\columnwidth}
w{r}{0.16\columnwidth}
>{\columncolor{colorgray}}w{r}{0.09\columnwidth}}
\hline
\textbf{Profile} & \textbf{Strategy} & \textbf{Commits} & \textbf{Stale} & \textbf{Amb.} & \textbf{Rate (\%)} & \textbf{p95} \\
\hline
 & \textsc{Sync} & 9{,}698 & 3 & 0 & 0.03 & 4.54 \\
 & \textsc{Push} & 9{,}711 & 5 & 2 & 0.05--0.07 & 1.17 \\
 & \textsc{Lease} & 9{,}710 & 15 & 1 & 0.15--0.16 & 5.75 \\
\multirow{-4}{*}{Normal} & \textsc{Fence} & 9{,}707 & 2 & 2 & 0.02--0.04 & 0.82 \\
\hline
 & \textsc{Sync} & 9{,}678 & 29 & 0 & 0.30 & 38.56 \\
 & \textsc{Push} & 9{,}690 & 21 & 1 & 0.22--0.23 & 59.56 \\
 & \textsc{Lease} & 9{,}690 & 30 & 0 & 0.31 & 38.57 \\
\multirow{-4}{*}{Delayed} & \textsc{Fence} & 9{,}740 & 38 & 1 & 0.39--0.40 & 0.81 \\
\hline
 & \textsc{Sync} & 9{,}323 & 29 & 1 & 0.31--0.32 & 41.42 \\
 & \textsc{Push} & 9{,}480 & 37 & 1 & 0.39--0.40 & 78.57 \\
 & \textsc{Lease} & 9{,}377 & 50 & 0 & 0.53 & 40.83 \\
\multirow{-4}{*}{Partition} & \textsc{Fence} & 9{,}861 & 156 & 2 & 1.58--1.60 & 0.76 \\
\hline
\end{tabular}%
}
\par\vspace{2pt}
\parbox{\columnwidth}{\scriptsize \textit{Columns:} Stale, confirmed stale commits; Amb., ambiguous commits; Rate, stale commits per commit, as a range when ambiguous commits exist; p95, worker-to-commit latency in ms at the upper bracket endpoint. Each row offers 10{,}800 actions. \textsc{Push} and \textsc{Lease} use 50~ms budgets.}
\vspace{-8pt}
\end{table}

%% file: Tables/T6_Workflow_Partition.tex
\begin{table}[t]
\caption{Stale Commits per Workflow Under Partition.}
\label{tab:workflow}
\centering
\footnotesize
\setlength{\tabcolsep}{3pt}
\renewcommand{\arraystretch}{1.12}
\begin{tabular}{%
>{\raggedright\arraybackslash\columncolor{colorgray}}p{50pt}
>{\raggedleft\arraybackslash}p{43pt}
>{\raggedleft\arraybackslash\columncolor{colorgray}}p{43pt}
>{\raggedleft\arraybackslash}p{43pt}
>{\raggedleft\arraybackslash\columncolor{colorgray}}p{43pt}}
\hline
\textbf{Workflow} & \textsc{\textbf{Sync}} & \textsc{\textbf{Push}} & \textsc{\textbf{Lease}} & \textsc{\textbf{Fence}} \\
\hline
VRP & 11/2{,}663 & 16/2{,}742 & 20/2{,}680 & 71/2{,}887 \\
Auto & 6/3{,}348 & 8/3{,}389 & 11/3{,}364 & 32/3{,}494 \\
P\&C & 12/3{,}312 & 13/3{,}349 & 19/3{,}333 & 53/3{,}480 \\
\hline
\end{tabular}
\par\vspace{2pt}
\parbox{\columnwidth}{\scriptsize Confirmed stale commits over commits, zero offset, \textsc{Push} and \textsc{Lease} at 50~ms. \textit{Abbreviations:} VRP, variable recurring payment; P\&C, property and casualty.}
\vspace{-8pt}
\end{table}

%% file: Tables/T4_Reconciliation.tex
\begin{table}[t]
\caption{End-to-End Auto Reconciliation.}
\label{tab:reconciliation}
\centering
\footnotesize
\setlength{\tabcolsep}{3pt}
\renewcommand{\arraystretch}{1.12}
\resizebox{\columnwidth}{!}{%
\begin{tabular}{%
>{\raggedright\arraybackslash\columncolor{colorgray}}p{0.12\columnwidth}
w{r}{0.12\columnwidth}
>{\columncolor{colorgray}}w{r}{0.12\columnwidth}
w{r}{0.10\columnwidth}
>{\columncolor{colorgray}}w{r}{0.16\columnwidth}
w{r}{0.16\columnwidth}}
\hline
\textbf{Strategy} & \textbf{Commits} & \textbf{Adjust.} & \textbf{Amb.} & \textbf{Detect p95} & \textbf{Apply p95} \\
\hline
\textsc{Sync}  & 10{,}261 & 1{,}049 & 0 & 219.42 & 0.50 \\
\textsc{Push}  & 10{,}307 & 1{,}091 & 3 & 223.14 & 1.00 \\
\textsc{Lease} & 10{,}292 & 1{,}063 & 1 & 219.47 & 0.75 \\
\textsc{Fence} & 10{,}427 & 1{,}184 & 2 & 218.96 & 0.53 \\
\hline
\end{tabular}%
}
\par\vspace{2pt}
\parbox{\columnwidth}{\scriptsize \textit{Columns:} Commits, committed auto actions; Adjust., expected adjustments applied; Amb., historical commits with ambiguous order; Detect p95, authority record to detection in ms; Apply p95, detection to durable adjustment in ms. Zero clock offset, all three fault profiles pooled. No missed, unnecessary, or duplicate adjustments occurred.}
\vspace{-8pt}
\end{table}

%% file: 8_Discussion.tex
\section{Discussion}
\label{sec:discussion}

\textbf{Choosing a strategy.}
No single strategy simultaneously minimized stale writes, latency, and lost commits. Under partition, synchronous reads achieved the lowest stale rate but incurred 41.4~ms p95 latency and the fewest commits. The fence was fastest and committed the most, but had the highest stale rate. \textsc{Push} achieved the lowest stale rate under delayed delivery, although it had the longest latency tail. \textsc{Lease} stale commits increased with the budget. Thus, 50~ms is recommended only as the shorter budget tested. For payment initiation under partition, synchronous reads had the lowest stale rate, followed by \textsc{Push} (Table~\ref{tab:workflow}). Neither eliminated stale commits, so both mitigate rather than prevent stale payments.

\textbf{Deployment scope.}
Table~\ref{tab:deployment} maps FRESCO across three business domains. Each domain pairs a distinct authority with a distinct writer. Banking evaluates eligibility at commit, whereas auto and property insurance evaluate it at capture time. This makes auto pricing particularly vulnerable to retroactive correction. Property triage must also address late or misassigned readings. The governing time determines whether writer-side prevention is sufficient or whether reconciliation is also required. The suggested strategies follow from the per-workflow results in Table~\ref{tab:workflow}.

\input{Tables/T5_Deployement_Scope}

\textbf{Fail-open fences.}
A writer-side fence protects only after the new version is installed. During a partition, the authority may record a withdrawal that the writer never receives. The fence then continues accepting writes under the old version. RQ1 measured this cost. \textsc{Sync}, \textsc{Push}, and \textsc{Lease} stop committing once evidence cannot be confirmed, while \textsc{Fence} fails open. Adding an expiry would address this gap, but the fence would then function as a lease. Deployments relying solely on fencing should treat partitions as a stale-write risk.

\textbf{Correction is unavoidable.}
Retroactive device-assignment corrections alter history after a valid commit, so no enforcement strategy can block them. A shared reconciler therefore complements enforcement at the writer rather than replacing it.

\textbf{Limitations.}
The testbed runs on a single host using SQLite stores. Loopback delays do not represent production networks or databases. Thirty paired seeds provide limited resolution for rare stale commits, so results are reported as counts with denominators. Writer restart was exercised only in deterministic checks, not in the randomized sweep. The sweep did not export the final property triage state, so late-evidence admission is supported by functional checks.

The checker and adapters follow the same workflow rules. Errors in those rules affect both. Each evidence key is revised at most once per trial, meaning that at most one revision can overlap a commit bracket. Workloads with repeated revisions would require the checker to evaluate each version within the bracket. Reconciliation adjusts only commits whose evidence became ineligible. A correction that keeps an action eligible but changes its correct value, such as a price, is not reconciled. Live settlement, hardware attestation, malicious authorities, and multi-host clocks remain outside the evaluation.

%% file: Tables/T5_Deployement_Scope.tex
\begin{table*}[t]
\caption{Deployment Scope by Business Domain.}
\label{tab:deployment}
\centering
\footnotesize
\setlength{\tabcolsep}{3pt}
\renewcommand{\arraystretch}{1.12}
\resizebox{\textwidth}{!}{%
\begin{tabular}{%
>{\raggedright\arraybackslash\columncolor{colorgray}}p{0.21\columnwidth}
>{\raggedright\arraybackslash}p{0.50\columnwidth}
>{\raggedright\arraybackslash\columncolor{colorgray}}p{0.11\columnwidth}
>{\raggedright\arraybackslash}p{0.54\columnwidth}
>{\raggedright\arraybackslash\columncolor{colorgray}}p{0.30\columnwidth}
>{\raggedright\arraybackslash}p{0.52\columnwidth}}
\hline
\textbf{Domain} & \textbf{Authority $\rightarrow$ Writer} & \textbf{Time} & \textbf{Main risk} & \textbf{Reconciliation} & \textbf{Suggested} \\
\hline
Banking (VRP) & Consent service $\rightarrow$ payment initiation & Commit & Payment after withdrawal is unauthorized & Low, forward only & \textsc{Sync}, or \textsc{Push} where latency matters \\
Auto (UBI) & Telematics provider $\rightarrow$ pricing engine & Capture & Correction invalidates past pricing & High, retroactive & \textsc{Sync}, or \textsc{Push} where latency matters, with reconciler \\
P\&C & Sensor registry $\rightarrow$ claims triage & Capture & Late or misassigned reading & Medium, late evidence & \textsc{Push} \\
\hline
\end{tabular}%
}
\par\vspace{2pt}
\parbox{\textwidth}{\scriptsize \textit{Columns:} Time, governing time for eligibility; Reconciliation, need to correct past decisions; Suggested, strategy with the best measured trade-off, which reduces but does not eliminate stale commits.
\textit{Abbreviations:} VRP, variable recurring payment; UBI, usage-based insurance; P\&C, property and casualty.}
\vspace{-8pt}
\end{table*}

%% file: 9_Conclusion.tex
\section{Conclusion}
\label{sec:conclusion}

When evidence and business effects commit in separate systems, a passed authorization check does not guarantee a valid commit. This paper introduced FRESCO, which compared four enforcement strategies across payment, pricing, and claims workflows. A bitemporal reference checker scored 4{,}860 paired trials at commit and after correction. Under partition, the fence completed the most actions but recorded 1.58\% stale commits, against 0.31\% for synchronous reads. Extending the lease budget from 50 to 200~ms raised stale commits about 4.5-fold. Reconciliation applied all 4{,}387 expected adjustments, with costs tracking commit volume rather than strategy. For payment initiation, synchronous reads or pushed invalidation reduce stale commits, though neither eliminates them. Fences require expiry wherever partitions occur, and retroactive domains such as usage-based pricing require a reconciler under any strategy. These results are from a single host with synthetic change histories. Future work will test multi-host deployments with production databases and live consent and telematics feeds.